\documentclass[aps, prl, twocolumn, nofootinbib, superscriptaddress,secnumarabic]{revtex4-2}
\usepackage{amsmath}
\usepackage{amssymb}
\usepackage{physics}
\usepackage{graphicx}
\usepackage{placeins}
\usepackage{latexsym}
\usepackage{amsfonts}
\usepackage{layout}
\usepackage{verbatim}
\usepackage{dcolumn}    
\usepackage{bm}         
\usepackage[T1]{fontenc}
\usepackage{bbold} 
\usepackage{lipsum}
\usepackage{mathrsfs}
\usepackage{mathtools}
\usepackage{graphicx}
\usepackage{tikz}
\usepackage{lipsum}
\usepackage{pgf}
\usepackage{xcolor}
\usepackage{hyperref}
\usepackage{tabularx}
\usepackage{cancel}
\usepackage[normalem]{ulem}
\hypersetup{colorlinks=true,linkcolor={red!50!black},citecolor={blue!50!black},urlcolor={blue!80!black}}
\usepackage[caption=false]{subfig}
\usepackage{lineno}
\begin{document}
%========================================================================
%========================================================================
\title{Macroscopic Quantum Coherence in Magnetic Vortices}
\author{Kunal Verma} \affiliation{Department of Physics, University of Basel, Klingelbergstrasse 82, 4056 Basel, Switzerland}
\author{Ji Zou}
\email{ji.zou@kfupm.edu.sa}
\affiliation{Physics Department, King Fahd University of Petroleum and Minerals, 31261, Dhahran, Saudi Arabia}
\affiliation{Quantum Center, KFUPM, Dhahran, Saudi Arabia}
\author{Daniel Loss} \affiliation{Department of Physics, University of Basel, Klingelbergstrasse 82, 4056 Basel, Switzerland}
\affiliation{Physics Department, King Fahd University of Petroleum and Minerals, 31261, Dhahran, Saudi Arabia}
\affiliation{Quantum Center, KFUPM, Dhahran, Saudi Arabia}
\affiliation{RDIA Chair in Quantum Computing}
\author{Jelena Klinovaja} \affiliation{Department of Physics, University of Basel, Klingelbergstrasse 82, 4056 Basel, Switzerland}
\date{\today}

%========================================================================
%========================================================================
\begin{abstract} 
We show that the helicity of a magnetic vortex confined in a nanoscale antiferromagnetic (AFM) dot can tunnel between opposite-helicity configurations, during which several hundred spins reorient collectively. Using collective-coordinate quantization and instanton methods, we derive the tunneling amplitude analytically and show that the AFM dynamics suppresses the effective mass of the helicity coordinate, yielding tunnel splittings at the near-Kelvin scale and placing macroscopic quantum coherence in topological textures within experimental reach. Remarkably, we find that distorting the vortex texture by modifying the dot geometry brings the splitting into the few-GHz range, enabling vortex qubit functionality with magnetic-field-free, all-electric control and sub-nanosecond single-qubit rotation timescales. Neighboring vortex qubits couple through magnon-mediated processes, suggesting a route to two-qubit entangling gates in a scalable network. These results establish vortex helicity in AFM nanostructures as a macroscopic collective degree of freedom for studying macroscopic quantum coherence and for topological-texture-based quantum information processing.
\end{abstract}
\maketitle

%========================================================================
%============================Section: Introduction======================
%========================================================================
{\it Introduction.} Although quantum effects are typically associated with microscopic systems, they can persist under suitable conditions in systems involving a macroscopic number of degrees of freedom~\cite{Leggett_1987}. The observation of such macroscopic quantum phenomena has attracted sustained interest, both for its fundamental implications, demonstrating effects such as interference and tunneling of a macroscopic collective mode~\cite{PhysRevLett.12.159, PhysRevB.61.8856,  takagi2002macroscopic, PhysRevLett.80.1576, PhysRevLett.46.211}, and for its relevance to the controlled realization of quantum dynamics at the macroscopic scale. Among these phenomena, macroscopic quantum tunneling is particularly notable, as it represents a genuinely quantum mechanical process lacking any classical analogue, and the measurement of quantities such as tunnel splitting provides a probe for estimating microscopic parameters like anisotropies and exchange energies. Josephson junctions constitute the most extensively studied platform in this context, where tunneling of superconducting phase difference has been observed \cite{JohnClarke1988, PhysRevLett.47.265, PhysRevLett.55.1908}.

Another prime platform for studying tunneling phenomena is provided by magnetic systems \cite{PhysRevLett.68.3092,  mqcferrimagnets1997_loss, PhysRevLett.80.169, mqcferrodomainwalls1997_loss, Thomas1996, PhysRevB.59.11792}, beginning historically with magnetic grains, where the magnetization or the Néel vector acts as a collective dynamical mode that can tunnel quantum mechanically between distinct easy-axis orientations separated by a magnetic anisotropy barrier. In recent years, the focus has shifted to tunneling processes in topologically protected magnetic textures \cite{dwqubits2023_ji,Li2024, Qu2025, Takei2018, zou2025topological,Zou2026,Trif2026,Bogdanov2020,skyrmionhelicityprb2022_christina, skyrmionqubit2021_christina, skyrmionqubitprl2022_xia, meronqubit2022_xia,josephsondevice2017_takei}, such as chiral domain walls (DWs) \cite{dwqubits2023_ji,Li2024, Qu2025, Takei2018, Zou2026,zou2025topological,Trif2026} and skyrmions \cite{Bogdanov2020, skyrmionhelicityprb2022_christina, skyrmionqubit2021_christina, skyrmionqubitprl2022_xia}, where the new collective mode is an internal degree of freedom characterizing the rotation of the texture. These developments open a broader route to coherent tunneling based on the quantized helicity of topological textures, but the coherent doublet is typically resolved at millikelvin temperatures and requires a local magnetic field or field gradient, which strongly constrain experimental access. This motivates a search for alternative textures that are easier to stabilize and control, with a level splitting large enough that macroscopic quantum coherence (MQC) remains observable without ultralow-temperature techniques.
    
%% FIG %%%
\begin{figure*}[!t]   
    \centering
    \hspace*{-2em}
\includegraphics[width=1.04\textwidth]{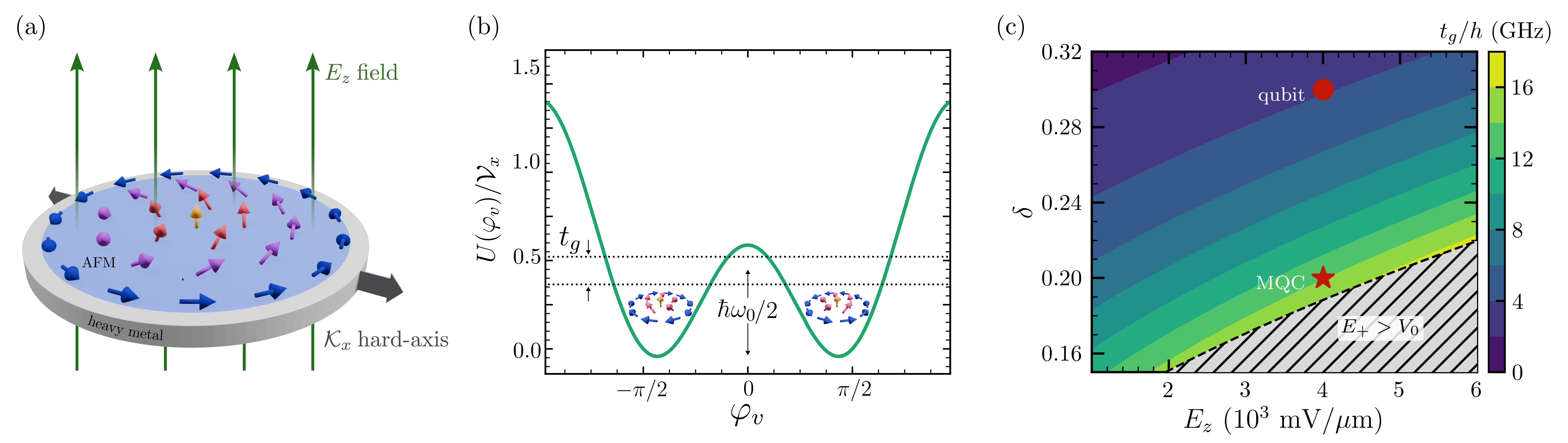}

    \vspace{-1em}
\caption{
(a) Schematic of an easy-plane AFM vortex confined in a disk, where the colored arrows denote the N\'eel field.
The heavy-metal rim induces iDMI, while $E_z$ (green vertical arrows) and $\mathcal{K}_x$ (gray horizontal arrows) together generate the helicity potential.
(b) Effective double-well potential $U(\varphi_v)$ for the vortex helicity, with lowest-state splitting $t_g$ and harmonic level spacing $\hbar\omega_0$.
(c) Tunnel splitting $t_g$ as a function of the dot ellipticity $\delta$ and electric field $E_z$, at fixed $\lambda/a = 10$. In the hatched region the harmonic estimate of the upper doublet state, $E_+ \approx \hbar\omega_0/2 + t_g/2$, exceeds the barrier $V_0$. The red star marks the point used for the MQC estimates ($\delta = 0.20$), and the circle a second point at larger ellipticity ($\delta = 0.30$) used for qubit estimates (see \textit{Defining the qubit}). We use round, experimentally reasonable values to illustrate a viable operating regime: $\mathcal{J} = 80\,\text{K}$, $\mathcal{K}_z = 3.2\times10^{18}\,\text{K/m}^2$, $\mathcal{K}_x = 0.2\,\mathcal{K}_z$, $E_z = 4000\,\text{mV/}\mu\text{m}$, $a = t_z = 5\,\text{\AA}$, $z = 4$ and $S = 1$, with the polarization anchored to $P_0 = 700\,\mu\text{C/m}^2$ as a representative polarization scale for type-II multiferroics, based on $\text{DyVO}_3$~\cite{DyVO3}.
}
\label{fig1:mqc_summary}
\end{figure*}
%%% FIG %%%
In this work, we focus on \textit{vortex} textures in antiferromagnetic nanodots, stabilized and confined to the nanoscale by interfacial Dzyaloshinskii–Moriya interaction (iDMI) at the dot boundary~\cite{afmvortices2025_ji}, as shown in Fig.~\ref{fig1:mqc_summary}(a). By combining electric fields and coupling to nanomagnets, we demonstrate tunable and magnetic-field-free control over the tunneling dynamics of the vortex \textit{helicity}, which acts as the  macroscopic collective mode. We propose the vortex helicity as a collective coordinate for studying MQC, with an estimated tunnel splitting at a near-Kelvin energy scale. These results establish nanoscale vortices as a promising platform for realizing collective two-level quantum dynamics in magnetic systems, with direct relevance to scalable quantum architectures.

%========================================================================
%============================Section: Model==============================
%========================================================================
{\it Model.} We consider a thin elliptical antiferromagnetic disk with easy-plane anisotropy, described by the effective low-energy Lagrangian $\mathcal{L}[\mathbf{n}] = S \int \dd^2 \mathbf{r} \, \rho \, \dot{\mathbf{n}}^2/2 - U_0[\mathbf{n}]$, where $S$ is the spin length and $\rho = \hbar^2 t_z/(2\mathcal{J}za^3)$ is an effective inertia density set by the lattice constant $a$, the vertical thickness $t_z$, the coordination number $z$, and the exchange $\mathcal{J}$. 

The potential energy is
\begin{align}
    U_0[\mathbf{n}] = \frac{1}{2}\int \dd^2 \mathbf{r} \, \qty[\mathcal{J} (\nabla \mathbf{n})^2  + \mathcal{K}_z n_z^2],
    \label{oghamiltonian}
\end{align}
where the exchange stiffness $\mathcal{J}$ and the hard-axis anisotropy $\mathcal{K}_z$ penalize non-uniform textures and out-of-plane orientations, respectively, and together set the characteristic length $\lambda = \sqrt{\mathcal{J}/\mathcal{K}_z}$. We henceforth rescale all lengths as $\mathbf{r}  \to \lambda \mathbf r$ and consider a weakly elliptical disk with semi-axes $1$ and $1+\delta$ ($0<\delta < 1$).

Since $U_0$ penalizes both gradients and out-of-plane tilts, its natural ground state is a uniform in-plane N\'eel vector. To stabilize a vortex instead, we introduce a heavy metal at the disk boundary [Fig.~\ref{fig1:mqc_summary}(a)], which provides an iDMI term that acts as an effective chemical potential for vortex configurations,
\begin{equation}
    U_0[\mathbf{n}] \to U[\mathbf{n}] = U_0[\mathbf{n}] - \oint_{\partial \Omega} \dd \ell_\mu \, (\mathcal{D} \hat{\bm z}) \cdot (\mathbf{n} \times \partial_\mu \mathbf{n}),
\end{equation}
favoring an in-plane winding of the texture at the boundary. A system size $\sim\lambda$  stabilizes the vortex as the ground state and pins its core to the disk center when the iDMI is comparable to the exchange stiffness,
$\mathcal{D} \gtrsim \mathcal{J}$~\cite{afmvortices2025_ji}. With the parameterization $\mathbf{n}(\mathbf{r}) = (\sin \Theta \cos \Phi, \sin \Theta \sin \Phi, \cos \Theta)$, the vortex ansatz reads
\begin{align}
    \Theta(r, \phi) = \Theta_0(r), \quad \Phi(\phi) = \phi + \varphi_v - \delta \sin 2\phi,
    \label{vortexansatz}
\end{align}
where $\delta$ also sets the angular distortion of the vortex (Appendix~\ref{app:vortex}). Crucially, the iDMI fixes only the charge of the vortex, not its helicity: $\varphi_v$ remains a zero-mode, since its variations leave $U[\mathbf{n}]$ invariant. The precise form of $\Theta_0(r)$ is not essential for what follows, provided that it approximately points in-plane at the boundary. A representative profile is specified later where needed.
%========================================================================
%=============Section: Macroscopic quantum coherence=====================
%========================================================================

{\it Macroscopic quantum coherence.}
    To observe macroscopic quantum coherence, we engineer a potential for the helicity $\varphi_v$ by adding energetic contributions that break the $U(1)$ symmetry,
    \begin{equation}
        \Delta U[\mathbf{n}] = \int \dd^2 \mathbf{r} \, \qty[\mathcal{K}_x n_x^2 + \mathbf{E} \cdot \bm{\mathcal{P}} (\mathbf{r})],
        \label{perturbation}
    \end{equation}
    where $\mathcal{K}_x$ is a strain-induced (weaker than $\mathcal{K}_z$) hard-axis anisotropy along $x$, and the second term couples an external electric field $\mathbf{E} = E_z\:\hat{z}$ to the polarization density $\bm{\mathcal{P}(\mathbf{r})}$ induced by the non-collinear spin texture~\cite{Matsukura2015, PhysRevLett.95.057205}, where $P_0$ sets the scale of the induced polarization (Appendix ~\ref{app:vortex}). The anisotropy breaks the $U(1)$ symmetry down to $\mathbb{Z}_2$, generating a double well potential [Fig.~\ref{fig1:mqc_summary}(b)] once the disk is elliptical, while the electric coupling tunes the barrier between the wells.
    
    We obtain the effective dynamics of $\varphi_v$ by the collective-coordinate approach~\cite{PhysRevB.53.3237}. With the energy hierarchy $\mathcal{J} \gg \mathcal{K}_x a^2, \, E_z P_0 a^4/\lambda$, inserting the vortex ansatz [Eq.~\eqref{vortexansatz}] into $\Delta U$ [Eq.~\eqref{perturbation}] yields the Lagrangian $L = M \dot{\varphi}_v^2/2 - U(\varphi_v)$, with
    \begin{align}
        U(\varphi_v) = \mathcal{V}_x \cos^2 \varphi_v - \varepsilon_z \cos \varphi_v,
        \label{doublewell}
    \end{align}
where $\mathcal{V}_x = \beta_1 \mathcal{K}_x \delta \lambda^2$, $\varepsilon_z = \beta_2 E_z P_0 a^2 \lambda$, and $M = \beta_3 S \lambda^2 \rho$. The dimensionless coefficients $\beta_1, \beta_2, \beta_3$ are profile-dependent integrals of order unity, and depend on $\delta$ as specified in Appendix~\ref{app:vortex}. For our estimates, we take $\Theta_0(r) = 2\arctan(r)$.

The two terms in Eq.~\eqref{doublewell} combine into a symmetric double-well potential, whose minima define a low-energy subspace spanned by two macroscopically distinct states of opposite helicity, $\ket{\circlearrowleft} \equiv \ket{\varphi_v \approx +\pi/2}$ and $\ket{\circlearrowright} \equiv \ket{\varphi_v \approx -\pi/2}$, each localized in one well [Fig.~\ref{fig1:mqc_summary}(b)]. These configurations differ by the collective reorientation of approximately $N$ lattice spins across the vortex, so their quantum superposition is macroscopic~\cite{Leggett_1987}.

Because the double well is symmetric, the two helicity states hybridize into equal superpositions $(\ket{\circlearrowleft} \pm \ket{\circlearrowright})/\sqrt{2}$. The resulting doublet is split by a tunnel amplitude $t_g$, which is the hallmark of MQC. We estimate $t_g$ in the instanton approximation, $t_g \approx 4 \hbar \omega_0 \sqrt{S_\text{inst}/2\pi\hbar} \, e^{-S_\text{inst}/\hbar}$, with the action 
$S_\text{inst} = 2\sqrt{2M\mathcal V_x}[\sqrt{1-j_z^2}-j_z\arccos j_z]$, where $j_z \equiv \varepsilon_z/2\mathcal{V}_x$ sets the barrier suppression, and is finite but small $|j_z|<1$. The barrier height and intrawell level spacing are $V_0 = \mathcal{V}_x (1 - j_z)^2$ and ${\omega_0} = \sqrt{2 \mathcal{V}_x (1 - j_z^2)/M}$.

Note that the ellipticity $\delta$ is essential here. On a circular disk $(\delta = 0)$, the vortex texture samples all in-plane directions equally, so $\mathcal{K}_x$ cannot distinguish between different helicities and $\mathcal{V}_x$ vanishes. A finite $\delta \neq 0$ breaks this rotational symmetry, giving $\mathcal{V}_x \propto \mathcal{K}_x \delta$. Therefore, increasing $\delta$ raises the barrier height and suppresses $t_g$ exponentially, while increasing $E_z$ (and thus $j_z$) lowers the barrier height and enhances $t_g$.

Figure~\ref{fig1:mqc_summary}(c) shows $t_g$ as a function of $\delta$ (fixed by the dot geometry at fabrication) and a tunable field $E_z$, for representative material parameters. Since both a smaller $\delta$ and a larger $E_z$ suppress the barrier, they enhance $t_g$, but only as long as the states remain localized within the wells. The hatched region marks where the first excited state at $E_+ \approx \hbar\omega_0/2 + t_g/2$ exceeds the barrier height $V_0$, so the states delocalize over $\varphi_v$, cease to describe opposite helicities, and the instanton approximation is no longer valid. We consider a representative point (red star, $\delta = 0.2$) that balances a large splitting against sufficient localization, giving $t_g = 0.67$ K ($14$ GHz) with $\hbar\omega_0/t_g = 6.2$. This realizes MQC between the opposite helicities $\ket{\circlearrowleft}$ and $\ket{\circlearrowright}$ differing by a reorientation of $N \simeq 377$ spins, with a tunnel splitting at the near-Kelvin scale. The second point (red circle, $\delta = 0.30$) lies deeper in the well and has a much smaller splitting, better suited to qubit operations as discussed in the next section.

%========================================================================
%======================Section: Defining the qubit=======================
%========================================================================
{\it Defining the qubit.} We now exploit this MQC to define a \textit{vortex qubit} for quantum information processing, operating at the alternative point (red circle, $\delta = 0.30$) in Fig.~\ref{fig1:mqc_summary}(c) where the splitting drops to $t_g = 185$ mK ($3.85$ GHz) and $\hbar\omega_0/t_g = 29$. The opposite helicity states are then strongly localized and well separated from the rest of the spectrum. All estimates below refer to this operating point. 

The symmetric double well already hybridizes the two helicities through tunneling. To control the qubit, we add a detuning that biases one helicity over the other.
To achieve this, we couple two nanomagnets to opposite edges of the elliptical disk via an exchange interaction, with their magnetizations aligned tangentially to the boundary. When the two moments have the same circulation around the disk, they break the degeneracy between the two minima and induce a finite detuning. For nanomagnets pointing tangentially next to the $\phi=0$ and $\phi=\pi$ edges of the disk, the coupling is as follows
\begin{align}
    \Delta U_m \approx S_m\mathcal{J}_m
    \left[-n_y(\phi=0)+n_y(\phi=\pi)\right]_{r=1},
    \label{Eq:coupling}
\end{align}
where $S_m$ is the spin length of the nanomagnet and $\mathcal{J}_m$ is the coupling strength. In collective coordinates, this contributes a $-2S\mathcal{J}_m\sin\varphi_v$ term to the potential energy, biasing the two wells by a detuning $\varepsilon = - 4S\mathcal{J}_m$. Assuming a reasonable coupling $\mathcal{J}_m = 27.7$ mK results in a detuning $|\varepsilon| = 111$ mK ($2.3$ GHz). The detuning vanishes when the nanomagnet moments have opposite circulation around the disk and can be tuned dynamically by reorienting them electrically via spin-orbit torque~\cite{Polley2023} or optically through ultrafast helicity-dependent switching~\cite{Stanciu2007}.

Projecting onto the low-energy subspace spanned by $\{\ket{\circlearrowleft},\ket{\circlearrowright}\}$, the tunneling yields a $- t_g \sigma_x/2$ term and the detuning term yields a $ \varepsilon \sigma_z/2$ term. This gives the effective vortex qubit Hamiltonian (Appendix \ref{app:qubit})
\begin{align}
    \hat{H}_v = - \frac{t_g}{2} \hat{\sigma}_x  + \frac{\varepsilon}{2} \hat{\sigma}_z. \label{eq:hamiltonian}
\end{align}
The qubit frequency is defined by $\Omega = \smash{\sqrt{\varepsilon^2 + t_g^2}/\hbar}$, giving $\hbar\Omega = 215$ mK, or $\Omega/2\pi = 4.49$ GHz. Compared with the MQC point, the lower frequency also suppresses relaxation, since $\Gamma_1 \propto \Omega$.

%========================================================================
%======================Section: Qubit control============================
%========================================================================
{\it Qubit control}. Following directly from the qubit Hamiltonian, time evolution under $\hat H_v$ gives the unitary $U(t)=\exp(-i\Omega t\,\bm{\hat m}\cdot\bm{\hat\sigma}/2)$, a rotation by $\Omega t$ about the axis $\bm{\hat m}=(\sin\psi,0,\cos\psi)$ with $\tan\psi=-t_g/\varepsilon$. The rotation axis is set electrically through the ratio $t_g/\varepsilon$ (tunable via the field $E_z$ and the nanomagnet detuning), and a full rotation takes $t_{2\pi}=2\pi/\Omega\approx0.2\,$ns. Additionally, rotations about two non-parallel such axes furnish a universal single-qubit gate set \cite{Barenco1995}. This all-electric, free-evolution control operates one to two orders of magnitude faster than the coherence times estimated below.

%========================================================================
%======================Section: Vortex interactions======================
%========================================================================
{\it Vortex interactions and scalability}. Direct interlayer exchange coupling between vortices, analogous to coupling schemes proposed for skyrmion qubits \cite{skyrmionqubit2021_christina}, provides a simple and straightforward route toward entangling two-qubit gates. However, this route lacks the possibility of efficiently scaling up and creating large qubit networks.

A scalable scheme is to mediate interactions through magnonic excitations. To achieve this, we use the same nanomagnets introduced for generating the detuning, but orient their magnetization along the $\hat{x}$ direction, as illustrated in Fig.~\ref{magnon}. Without any detuning, the interaction Hamiltonian is
\begin{align}
    H = \sum_{i=1}^2 \qty[-\frac{t_g^{(i)}}{2}\sigma_x^{(i)} + \kappa_i \mathbf{S}_m \cdot \mathbf{n}_i] - K S_{x,m}^{\:2}\:\:,
\end{align}
where $\mathbf{n}_1 = \mathbf{n}(r = 1, \phi = 0; \varphi_1)$ and $\mathbf{n}_2 = \mathbf{n}(r = 1, \phi = \pi; \varphi_2)$ are the spins sitting at the edge of the two qubits that couple to the nanomagnet $\mathbf{S}_m$ (spin length $S_m = |\mathbf{S}_m|$) with coupling strengths $\kappa_1$ and $\kappa_2$ respectively~\cite{PhysRevB.92.020409,yntc-7fvx}. The anisotropy $K$ gaps the nanomagnet mode.

We derive the qubit-qubit interaction mediated via magnonic excitations by starting with a Holstein-Primakoff transformation to perform a magnon mapping, and proceeding with a Schrieffer-Wolff transformation to integrate out the magnonic degrees of freedom (Appendix \ref{app:magnon}). This results in an effective $XX$ interaction $\hat{H}_{\rm eff} = -\hbar g\, \hat{\sigma}_x^{(1)} \otimes \hat{\sigma}_x^{(2)}$, with the coupling coefficient
\begin{align}
    g = \frac{\kappa_1 \kappa_2 S_m \omega_b}{2\hbar^2}
\qty( \frac{1}{\Omega_1^2 - \omega_b^2} + \frac{1}{\Omega_2^2 - \omega_b^2}),
\end{align}
where $\omega_b = 2KS_m/\hbar$ is the magnon frequency, and $\Omega_i$ are the qubit frequencies. Unlike direct exchange coupling, magnon-mediated interactions naturally allow an extension to larger and scalable qubit networks [Fig.~\ref{magnon}].

In a frame rotating at the qubit frequency,  and for $g \ll \Omega$ with the two qubits at resonance ($\Omega_1 = \Omega_2 = \Omega$), the coupling reduces to the $XY$ form $(-\hbar g/2) (\hat{\sigma}_x^{(1)} \hat{\sigma}_x^{(2)} + \hat{\sigma}_y^{(1)} \hat{\sigma}_y^{(2)})$, and the two qubits become entangled by
\begin{align}
    \hat{\mathcal U}^{(2)} = \exp\qty[\frac{igt}{2} \qty(\hat{\sigma}_x^{(1)} \otimes \hat{\sigma}_x^{(2)} + \hat{\sigma}_y^{(1)}\otimes \hat{\sigma}_y^{(2)})],
\end{align}
which generates a $\sqrt{i\mathrm{SWAP}}$ gate up to single-qubit rotations when
$|g|t = \pi/4$. A given link is switched off by gating the exchange $\kappa_i$
between the nanomagnet and the vortex edge, since $g \propto \kappa_1 \kappa_2$,
so that individual links in the network of Fig.~\ref{magnon} can be
addressed selectively.

To get some numerical estimates, we assume a nanomagnet with $S_m = 100$ and $\kappa_1/h \approx \kappa_2/h \approx 200 \: \text{MHz}$, and a magnon frequency $\omega_b/2\pi \approx 10 \: \text{GHz}$. In the absence of detuning, $\hbar \Omega = t_g$, so $\Omega/2\pi\approx 3.85 \, \text{GHz} \: (185 \,\text{mK})$, resulting in $|g|/2\pi \approx 470$ MHz and a $\sqrt{i\mathrm{SWAP}}$ gate time of $t = \pi/(4|g|) \approx 0.27 $ ns, well within the qubit lifetime estimates.
%%% FIG %%%
\begin{figure}[!t]
    \centering
\includegraphics[width=0.475\textwidth]{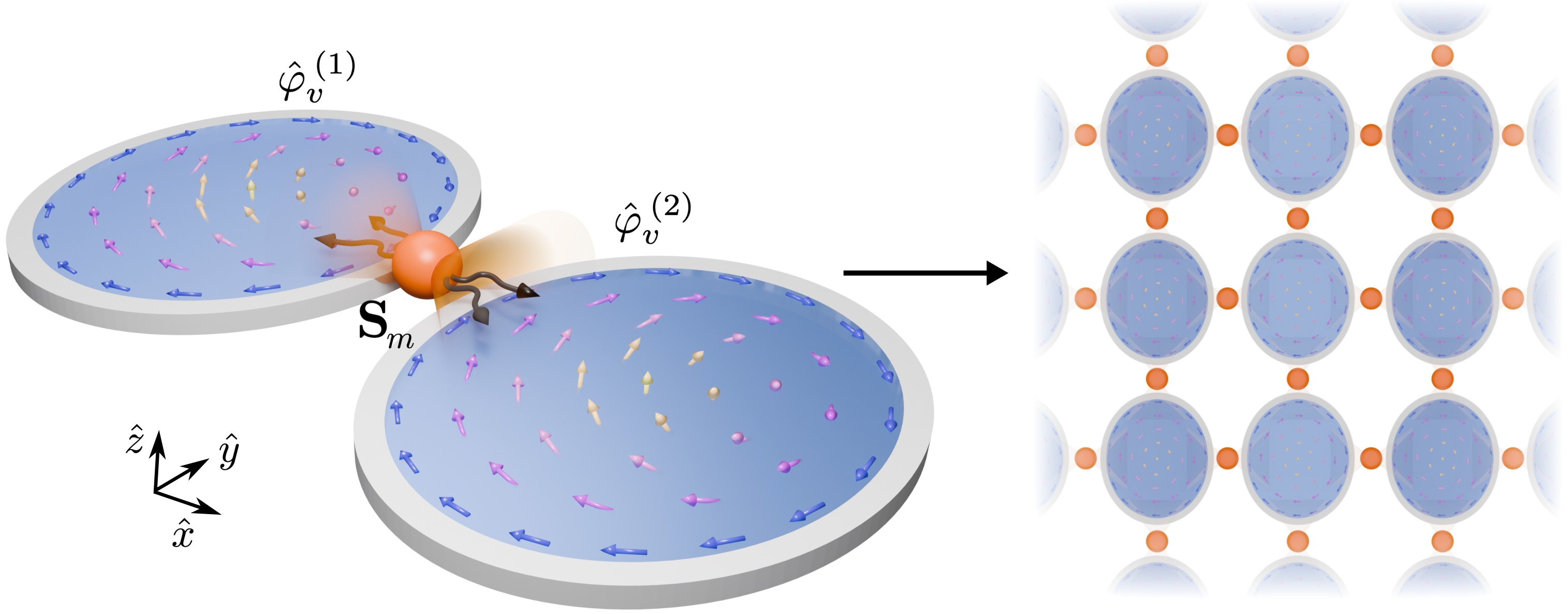}
    % \vspace{-1em}
 \caption{Magnon-mediated coupling between vortex qubits. A nanomagnet (orange) placed between neighboring disks mediates effective interactions between vortex helicities and naturally extends to scalable nearest-neighbor qubit networks.}
    \label{magnon}
\end{figure}
%%% FIG %%%

%========================================================================
%======================Section: Vortex Decoherence======================
%========================================================================
{\it Decoherence and Qubit Noise}. 
The helicity coordinate $\varphi_v$ experiences stochastic fluctuations, which we model through the fluctuating potential $V(\varphi_v) \to V(\varphi_v) + \xi(t) \varphi_v$. The damping enters through the Rayleigh dissipation function $R = \tilde{\alpha}\dot{\varphi}_v^2/2$, with $\tilde{\alpha} = \alpha \hbar S \beta_3(\delta)(\lambda/a)^2$ being the effective damping parameter, where $\beta_3(\delta)$ is the same profile integral that sets the effective mass (Appendix~\ref{app:vortex}) and $\alpha$ is the Gilbert damping. The noise $\xi$ is characterized by $\expval{\xi(t)} = 0$ and $\expval{ \xi(t) \xi (t')} = C_\xi(t - t')$, with $C_\xi(t-t')$ as the inverse Fourier transform of the spectral function for an Ohmic bath  $C_\xi (\omega) =\tilde{\alpha} \hbar {\omega} \coth \qty({\hbar \omega}/{2 k_B T})$.

The fluctuation in $\varphi_v$ induces changes in both the detuning $\varepsilon$ and the tunnel barrier height $V_0$, which further affect the tunneling rate $t_g$. Projecting the fluctuating potential onto the qubit subspace, we can write the noise Hamiltonian as
\begin{gather}
    \delta \hat H = \bar{\gamma}_z \, \xi(t) \, \hat{\sigma}_z + \frac{1}{2} \pdv{t_g}{V_0}\Big|_{V_0 (\xi = 0)} \xi(t) \: \hat{\sigma}_x,
\end{gather}  
with $\bar{\gamma}_z = (\pi/2 - \arcsin j_z)/\sqrt{1-p^2}$, where $p$ is the overlap of the two localized Gaussian states (Appendix~\ref{app:qubit}). This results in a relaxation rate $\Gamma_1 = T_1^{-1} =  ({2 \bar{\gamma}_z^2/\hbar^2) \, C_\xi(\Omega)} \sin^2 \psi$. Further, the dephasing rate is given by $\Gamma_2 = T_2^{-1}=\Gamma_1/2 + \Gamma_\phi$ where $\Gamma_\phi = (2 \bar{\gamma}_z^2/\hbar^2) \, {C_\xi(0)} \cos^2 \psi$. 

Using the qubit operation parameters, we estimate $\partial t_g/\partial V_0 \ll \bar{\gamma}_z$, so the $\hat{\sigma}_x$ term is negligible. Together with an operation temperature of $T \approx 30\,$mK, where $k_B T \ll \hbar \Omega$, the relaxation and dephasing rates can be approximated as
\begin{align}
    \Gamma_1 \approx \frac{2\bar{\gamma}_z^2 \tilde{\alpha} \Omega}{\hbar} \sin^2 \psi, \qquad \Gamma_\phi \approx \frac{4 \bar{\gamma}_z^2 \tilde{\alpha} k_B T}{\hbar^2} \cos^2 \psi.
\end{align}
Assuming an ultralow Gilbert damping factor~\cite{Serha2026} in the range $\alpha \sim 10^{-5}-10^{-6}$, we obtain $T_1 \approx 3.4-34\,$ns and $T_2 \approx 5.7-57\,$ns, resulting in a quality factor $Q = \Omega T_2/2\pi \approx 2 \times 10^1 - 2 \times 10^2$. Since $\Gamma_1 \propto \Omega$, the lower frequency of this operating point (red circle) yields longer coherence times than would be obtained at the MQC point (red star).

%========================================================================
%======================Section: Vortex Readout===========================
%========================================================================

{\it Initialization and readout}. Initialization is achieved using the same detuning mechanism employed for qubit control. By increasing the detuning such that $|\varepsilon| \gg t_g$, the double-well potential becomes strongly biased and the ground state approaches a localized helicity state. Cooling under this bias initializes a well-defined helicity state, after which the detuning is reduced adiabatically to its operating value.

The vortex helicity can be read out by using the edge nanomagnets as local probes. Opposite helicities give opposite local Néel-vector orientations at the disk boundary, which generate exchange fields of opposite sign on the adjacent nanomagnets [via the same coupling as in Eq.~\eqref{Eq:coupling}]. This produces a helicity-dependent shift of the nanomagnet's ferromagnetic-resonance frequency \cite{RUBINSTEIN1999299}. By weakly probing the resonance spectrum of the edge nanomagnet, the helicity state can therefore be identified from the sign of the frequency shift.
%========================================================================
%===========================Section: Discussion=============================
%========================================================================

{\it Discussion}. The helicity of a vortex in an antiferromagnetic dot is a collective coordinate governing several hundred spins, and its double-well potential is set by two knobs. The ellipticity of the dot combined with strain-induced in-plane anisotropy  generates the tunnel barrier, and the electric field tunes the height. For a shallow barrier, the tunnel splitting reaches the near-Kelvin scale, and the setup can be used to study MQC between states with macroscopically distinct helicities. However, for a stronger barrier, the tunnel splitting falls to a few GHz, and a more elliptical dot of the same material can be used as a qubit with strongly localized basis states, and decent quality factors. Both regimes are reached in the same material and at the same applied field, differing only in the geometry of the dot. Together with magnon-mediated coupling between neighboring vortices, these features establish antiferromagnetic vortex helicity as a promising collective degree of freedom for studying MQC in topological spin textures, while also providing a platform for quantum information processing.

{\it Acknowledgments}. This work was supported in part by NCCR SPIN, a National Center of Competence in Research funded by the Swiss National Science Foundation (grant number 225153). This publication is based on work supported by King Fahd University of Petroleum \& Minerals. The authors at KFUPM acknowledges the Deanship of Research and the Center for Advanced Quantum Computing for the support received under Grant no. CUP25102 and no. INQC2600, respectively.

%========================================================================
%===========================End of the main text=========================
%========================================================================

\bibliographystyle{apsrev4-2}
\bibliography{refs}

\onecolumngrid
\clearpage
\setcounter{equation}{0}
{\centering
    \large{\textbf{{Supplemental Material for\\ ``Macroscopic Quantum Coherence in Magnetic Vortices"}}}
\par}

\bigskip
\author{Kunal Verma} \affiliation{Department of Physics, University of Basel, Klingelbergstrasse 82, 4056 Basel, Switzerland}
\author{Ji Zou}
\email{ji.zou@kfupm.edu.sa}
\affiliation{Physics Department, King Fahd University of Petroleum and Minerals, 31261, Dhahran, Saudi Arabia}
\affiliation{Quantum Center, KFUPM, Dhahran, Saudi Arabia}
\author{Daniel Loss} \affiliation{Department of Physics, University of Basel, Klingelbergstrasse 82, 4056 Basel, Switzerland}
\affiliation{Physics Department, King Fahd University of Petroleum and Minerals, 31261, Dhahran, Saudi Arabia}
\affiliation{Quantum Center, KFUPM, Dhahran, Saudi Arabia}
\affiliation{RDIA Chair in Quantum Computing}
\author{Jelena Klinovaja} \affiliation{Department of Physics, University of Basel, Klingelbergstrasse 82, 4056 Basel, Switzerland}

\maketitle

\appendix
\setcounter{section}{0}
\renewcommand{\thesection}{\Alph{section}} 
\refstepcounter{section}
\section*{Appendix \thesection: Vortex ansatz}
\label{app:vortex}
As remarked in the main text, we describe the vortex profile on an elliptical disk (described by $x^2 + y^2/(1+\delta)^2 = 1$) with the following ansatz
\begin{align}
    \Theta(r, \phi) = \Theta_0(r), \quad \Phi(\phi) = \phi + \varphi_v - \delta \sin 2\phi,
\end{align}
with $0<\delta<1$, and we assume the form $\Theta_0(r) = 2 \arctan(r)$ (in the rescaled units) for analytical tractability. We derive the effective dynamics of $\varphi_v$ due to perturbative energy contributions by plugging in the ansatz.
\subsubsection*{In-plane anisotropy $\mathcal{K}_x > 0$}
In the presence of an easy $yz-$plane (or hard $x-$axis) anisotropy, the change in energy is given by
\begin{align}
    \Delta {U}_{x} &= \mathcal{K}_x \int \dd^2 \mathbf{r} \: n_x^2 =  \mathcal{K}_x\cdot \lambda^2 \int_{-\pi}^{+\pi} \dd \phi \int_0^{\gamma(\phi)} r \dd r \: \sin^2 \Theta(r, \phi) \cos^2 \Phi(\phi),
\end{align}
where $\gamma(\phi) = 1+ \delta \sin^2\phi + \mathcal{O}(\delta^2)$ is the radial coordinate of the elliptical boundary. We expand the integrand to second order in $\delta$,
\begin{gather}
    \sin^2 \Theta(r, \phi) = \sin^2(\Theta_0), \quad  
    \cos^2 \Phi(\phi) = \cos^2(\phi + \varphi_v) + \delta \sin 2\phi \sin 2(\phi + \varphi_v) - \delta^2 \sin^2 2\phi \cos 2(\phi + \varphi_v) + O(\delta^3),
\end{gather}  
and split the limits of integration into bulk $(r: 0 \to 1)$ and rim $(r:1 \to \gamma(\phi))$ contributions,
\begin{align}
    \int_{-\pi}^{+\pi} \dd \phi \int_{0}^{\gamma(\phi)} r \dd r \ldots = \int_{-\pi}^{+\pi} \dd \phi \int_{0}^{1} r \dd r \ldots + \int_{-\pi}^{+\pi} \dd \phi \int_{1}^{1 + \delta \sin^2 \phi} r \dd r \ldots \quad +\mathcal{O}(\delta^3).
\end{align}
Corrections to $\gamma(\phi)$ at $O(\delta^2)$ are proportional to
$\sin^2\phi\cos^2\phi$, a pure fourth harmonic, and so are orthogonal to the
$\cos 2(\phi + \varphi_v)$ dependence of the integrand and contribute only a
$\varphi_v$-independent constant.
Retaining the helicity-dependent contributions through second order and dropping the constant energy offset, we get
\begin{align}
     \Delta U_x=\mathcal{V}_x\cos^2\varphi_v+\mathcal{O}(\delta^3), \qquad  
    \mathcal{V}_x =  \mathcal{K}_x\,\delta\,\lambda^2 \qty[\qty({4 \ln 2 - \frac{5}{2}}) \pi+\frac{3\pi}{4}\,\delta]. \label{DeltaUx}
\end{align}
The constant $\beta_1$ of the main text therefore acquires a $\delta$ dependence $\beta_1(\delta) = (4\ln2-\tfrac52)\pi+\tfrac{3\pi}{4}\delta$. Physically, the term \eqref{DeltaUx} shows that the minima of the energy lie at $\varphi_v = \pm \pi/2$, which are the  Bloch-type helicity textures that curl around the disk in a clockwise or anti-clockwise manner.

\subsubsection*{Out-of-plane electric field}
Certain magnetic materials, known as \textit{type-II multiferroics}, have the property that non-collinear spin textures induce an electric polarization via the spin-current mechanism \cite{PhysRevLett.95.057205}. This coupling to an external electric field provides a natural handle for tuning the height of the tunnel barrier.

The local dipole moment induced between spins $\mathbf{S}_i$ and $\mathbf{S}_j$ is given by
\begin{align}
    \mathbf{p}_{ij} = \zeta \: \hat{\bm e}_{ij} \times (\mathbf{S}_i \times \mathbf{S}_j),
\end{align} 
where $\hat{\bm e}_{ij}$ is the unit vector pointing from site $i$ to $j$. For an AFM, we can write $\mathbf{S}_i \times \mathbf{S}_j \simeq - S^2 a \, \mathbf{n} \times (\mathbf{e}_{ij} \cdot \nabla) \mathbf{n}$. We estimate the coupling as $\zeta S^2 = P_0 \: a^3$, where $P_0$ is the spontaneous polarization (units of $[Q][L^{-2}]$) of the type-II multiferroic material. Summing  all the local contributions over $t_z/a$ layers, we get the net dipole moment
\begin{align}
    \mathbf{d} = \sum_{\expval{i,j}} \mathbf{p}_{ij} = - P_0  \,t_z \, a \int \dd^2 \mathbf{r} \, \qty[ \hat{\bm x} \times (\mathbf{n} \times \partial_x \mathbf{n}) + \hat{\bm y} \times (\mathbf{n} \times \partial_y \mathbf{n})] \equiv \int \dd^2 \mathbf{r} \: \bm{\mathcal{P}(\mathbf{r}}).
\end{align}
Rescaling the spatial coordinates by the length scale $\mathbf{r} \to \lambda \mathbf{r}$, and setting $t_z = a$, we get the following coupling energy
\begin{align}
    \Delta {U}_E = \int \dd^2 \mathbf{r} \: \mathbf{E} \cdot \bm{\mathcal{P}}(\mathbf{r}) &= - P_0 \, a^2 \, E_z \cdot \lambda \int \dd^2 \mathbf{r} \: \hat{\bm z} \cdot \qty[\hat{\bm x} \times (\mathbf{n} \times \partial_x \mathbf{n}) + \hat{\bm y} \times (\mathbf{n} \times \partial_y \mathbf{n})] \nonumber \\
    &= - E_z P_0 a^2 \lambda \cos\varphi_v \int_{-\pi}^{\pi} \dd \phi \int_0^{\gamma(\phi)} \dd r \: r \: \frac{1}{2r} \qty[\sin 2 \Theta_0 + 2r \pdv{\Theta_0}{r}],
\end{align}
which is already non-zero at zeroth order in $\delta$. Splitting the radial integration as before,
the bulk region $r\in[0,1]$ gives $2\pi$ for $\Theta_0(r) = 2\arctan(r)$ and receives no
$\mathcal{O}(\delta)$ correction, while the rim shell contributes the integrand evaluated at the
boundary times the shell width,
\begin{align}
    \int_{-\pi}^{\pi} \dd \phi \int_0^{1} \dd r  \: \frac{1}{2} \qty[\sin 2 \Theta_0 + 2r \pdv{\Theta_0}{r}] + \int_{-\pi}^{\pi} \dd \phi \, (\delta \sin^2 \phi) \, \frac{1}{2} \qty[\sin 2 \Theta_0 + 2r \pdv{\Theta_0}{r}] \Bigg|_{r=1} = (2\pi + \pi \delta) + \mathcal{O}(\delta^2).
\end{align} 
Substituting back,
\begin{align}
    \Delta {U}_E &=  - \varepsilon_z  \cos \varphi_v + \mathcal{O}(\delta^2), \qquad \varepsilon_z = \qty(2 \pi + \pi \delta) E_z P_0 a^2 \lambda.
\end{align}
Therefore, the constant $\beta_2$ mentioned in the text is given by $\beta_2 (\delta) = 2 \pi + \pi \delta$. The presence of the $\cos \varphi_v$ variation controls the height of the barrier between the two minima. 

\subsubsection*{Inertia term}
Now that we have derived the effective potential energy function for the collective mode $\varphi_v$, we can also find the effective kinetic energy function. In the absence of any magnetic fields $\mathbf{h} = 0$,
\begin{align}
    T[\mathbf{n}] = S \int \dd^2 r \: \frac{\rho}{2} (\partial_t \mathbf{n})^2 .\label{kineticintegral}
\end{align}
The ``velocity" associated with the helicity of the vortex texture is given as follows
\begin{gather}
    (\partial_t \mathbf{n})^2 = \sin^2 \Theta \sin^2 \Phi \: \dot{\Phi}^2 + \sin^2 \Theta \cos^2 \Phi \: \dot{\Phi}^2 = \sin^2 \Theta \: \dot{\Phi}^2 = \sin^2\Theta \:\dot{\varphi_v}^2,
\end{gather}
which allows us to compute the integral \eqref{kineticintegral} analytically,
\begin{align}
    T[\mathbf{n}_0] = S \frac{\rho}{2} \lambda^2 \dot{\varphi_v}^2 \int_{-\pi}^{+\pi} \dd \phi \int_{0}^{\gamma(\phi)} \dd r \: r \sin^2\Theta_0 .
\end{align}
Splitting the radial integration as before,
\begin{align}
    \int_{-\pi}^{\pi} \dd \phi \int_0^{1} \dd r \: r \sin^2 \Theta_0 + \int_{-\pi}^{\pi} \dd \phi \: \delta \sin^2 \phi \: \qty[r \sin^2 \Theta_0]_{r=1} = 2\pi(2\ln 2 - 1) + \pi \delta + \mathcal{O}(\delta^2).
\end{align}
Substituting back,
\begin{align}
    T[\mathbf{n}_0] = \frac{1}{2} {M} \: \dot{\varphi_v}^2 , \qquad M = \qty[2 \pi (2 \ln 2 - 1) + \pi \delta] S \lambda^2 \rho,
\end{align}
where $M$ is the effective mass of the helicity coordinate. Therefore, the constant $\beta_3$ of the main text is given by $\beta_3 (\delta) = 2 \pi (2 \ln 2 - 1) + \pi \delta.$ Retaining $\varepsilon_z$ and $M$ to first order, and $\mathcal{V}_x$ to second order, the profile integrals reproduce the exact results to better than $6\%$ for $\delta \le 0.3$.
\refstepcounter{section}
\section*{Appendix \thesection: Deriving the qubit Hamiltonian}
\label{app:qubit}
To define the vortex qubit, let us focus on the potential energy as a function of $\varphi_v$  in the absence of detuning (introduced by nanomagnets, see Section \textit{Defining the qubit})
\begin{align}
    V(\varphi_v) = \mathcal{V}_x \qty(\cos^2 \varphi_v - 2 j_z \cos \varphi_v) ,\label{potential}
\end{align} 
where we have introduced the dimensionless quantity $j_z \equiv {\varepsilon_z}/{2 \mathcal{V}_x}$. This corresponds to a symmetric double well potential with minima at $\varphi_v^{(\pm)} = \pm \arccos(j_z)$, corresponding to positive and negative helicity of the vortex texture, respectively.

We focus on the regime where the dimensionless number $j_z$ is small but finite. In this limit, the tunneling processes are dominated in the domain $\varphi_v \in [-\pi, \pi]$. Therefore, we can compute the tunneling dynamics in the subspace spanned by the states $\ket*{\widetilde{+}} \equiv \ket*{\varphi_v^{(+)}}$ and $\ket*{\widetilde{-}} \equiv \ket*{\varphi_v^{(-)}}$ (although they might not be orthogonal).

\subsubsection{Detuning}
Before considering a finite detuning, let us construct an orthonormal basis for the helicity states. A natural but non-orthogonal choice of basis wavefunctions is given by the Gaussian states centered around the two minima of the symmetric double well:
\begin{align}
    \braket{\varphi}{\widetilde{+}} = \frac{\exp[-\qty(\varphi - \varphi_v^{(+)})^2/2\Phi_0^2]}{\pi^{1/4} \sqrt{\Phi_0}} , \qquad \braket*{\varphi}{\widetilde{-}} = \frac{\exp[-\qty(\varphi - \varphi_v^{(-)})^2/2\Phi_0^2]}{\pi^{1/4} \sqrt{\Phi_0}},
\end{align}
where $\Phi_0 = \sqrt{\hbar/(M\omega_0)}$ is the localization length of the wavefunction. Since the basis is not orthonormal, we can construct normalized symmetric and anti-symmetric linear combinations of the non-orthogonalized basis states
\begin{align}
    \ket{S} = \frac{\ket{\widetilde{+}} + \ket{\widetilde{-}}}{\sqrt{2(1 + p)}}, \qquad \ket{A} = \frac{\ket{\widetilde{+}} - \ket{\widetilde{-}}}{\sqrt{2(1 - p)}},
\end{align}
where $p \equiv \braket*{\widetilde{+}}{\widetilde{-}} = \text{exp}[-(\varphi_v^{(+)} - \varphi_v^{(-)})^2/4\Phi_0^2]$ is the overlap between non-orthogonalized states. We can switch back to the helicity basis by adding and subtracting the symmetric and anti-symmetric states $\ket*{\pm} = (\ket{S} \pm \ket{A})/{\sqrt{2}}$ which can be concisely written as 
\begin{align}
    \left(\begin{array}{c}
    \ket{+} \\ 
    \ket{-}
    \end{array}\right) = \frac{1}{\sqrt{2}}
    \left(\begin{array}{cc}
    1 & 1 \\ 
    1 & -1
    \end{array}\right) 
    \left(\begin{array}{c}
    \ket{S} \\ 
    \ket{A}
    \end{array}\right) = 
    P \left(\begin{array}{c}
    \ket*{\widetilde{+}} \\ 
    \ket*{\widetilde{-}}
    \end{array}\right), 
\end{align}
with $P$ being the change of basis matrix for $\{\ket*{\widetilde{\pm}} \} \to \{\ket*{\pm}\}$  
\begin{align}
    P = \qty(\frac{1}{\sqrt{1 + p}} + \frac{1}{\sqrt{1 - p}})\frac{\mathbb{I}}{2} + \qty(\frac{1}{\sqrt{1 + p}} - \frac{1}{\sqrt{1 - p}}) \frac{\sigma_x}{2},
\end{align}
which connects operators $\widetilde{O}$ in the old non-orthogonal basis to operators $\hat{O}$ in the new orthonormal basis by $\hat{O} = P \widetilde{O} P$. The resulting projection of the potential energy terms $\sin {\varphi}_v$ and $\cos {\varphi}_v$ in the qubit subspace is
\begin{gather}
    \sin {\varphi_v} \longrightarrow  \gamma_z \: \sigma_z, \quad \cos {\varphi_v} \longrightarrow \gamma_0 \mathbb{I} + \gamma_x \sigma_x, \\
    \text{where } \gamma_z \equiv \sqrt{\frac{1 - j_z^2}{1 - p^2}} \: e^{-\Phi_0^2/4}, \:\gamma_0 \equiv \frac{j_z - p^2}{1 - p^2 }\: e^{-\Phi_0^2/4},\: \gamma_x \equiv\frac{(1- j_z)p}{1 - p^2}  \: e^{-\Phi_0^2/4}. \nonumber
\end{gather} 

For the choice of parameters in the main text, $\gamma_0 \approx 0.11$, $\gamma_x \approx 0.002$, and $\gamma_z \approx 0.91$. We note that $\gamma_x \ll \gamma_z$. For following simplified estimates, we can set $\gamma_x = 0$ and $\gamma_z = 1$. These projections allow us to write both the tunneling and detuning contributions (introduced in main text) in the qubit subspace. Writing down the Lagrangian for the $\varphi_v$ degree of freedom
\begin{align}
    L(\varphi_v, \dot{\varphi_v}) = \underbrace{\frac{M}{2} \dot{\varphi_v}^2 - \mathcal{V}_x\qty(\cos^2 \varphi_v - 2j_z \cos \varphi_v)}_{L_0} - \underbrace{(- 2S \mathcal{J}_m \sin \varphi_v)}_{\delta V},
\end{align}
we see that $L_0$ primarily controls the tunneling dynamics, whereas the $\delta V$ provides the necessary detuning between the two wells. The tunneling yields in the qubit basis $- t_g \sigma_x/2$, and the detuning term yields a $ \varepsilon \sigma_z/2$ with $\varepsilon = 2(-2 S \mathcal{J}_m \gamma_z) \approx - 4 S \mathcal{J}_m$.  And finally, we can write down the effective two-level Hamiltonian for the vortex qubit
\begin{align}
    \hat H_v = - \frac{t_g}{2} \hat\sigma_x  + \frac{\varepsilon}{2} \hat\sigma_z.
\end{align}
For the qubit to operate optimally, we require both $t_g$ and $\varepsilon$ to be much smaller than the level spacing $\hbar \omega_0$ and the tunnel barrier height $V_0$ so that we do not accidentally enter the excited states and instead stay safely in the low-energy regime. For the numbers discussed in the main text, $t_g = 185~\rm{mK}$ and $\varepsilon = -111~\rm{mK}$ at the qubit operating point, with $\hbar \omega_0/t_g \approx 29$. 

\refstepcounter{section}
\section*{Appendix \thesection: Two-qubit gates via magnon mediated interactions}
\label{app:magnon}
Introducing exchange interactions between vortex qubits (with one on top of the other, separated by a thin nonmagnetic spacer layer) is one of the simplest ways to implement two-qubit gates in our setup. However, it lacks the possibility of efficiently scaling up and creating a qubit network. Here, we propose a magnetic vortex qubit network with qubit interactions mediated through magnonic excitations in a coupled nanomagnet. Assuming no detuning in the system, the complete Hamiltonian looks like
\begin{align}
    H = -\frac{t_g^{(1)}}{2} \hat\sigma_x^{(1)} - \frac{t_g^{(2)}}{2} \hat\sigma_x^{(2)} + \kappa_1 \mathbf{S}_m \cdot \mathbf{n}_1 + \kappa_2  \mathbf{S}_m \cdot \mathbf{n}_2 - K S_{x, m}^{\:2} \:\:,
\end{align}
where $\mathbf{n}_1 = \mathbf{n}(r = 1, \phi = 0, \varphi_1)$ and $\mathbf{n}_2 = \mathbf{n}(r = 1, \phi = \pi, \varphi_2)$ are the spins sitting at the edge of the two qubits that couple to the nanomagnet $\mathbf{S}_m$. The anisotropy term penalizes the nanomagnet when it tries to align outside the $x$-axis, and the coupling strengths between the spins on the qubit and the nanomagnet are $\kappa_1$ and $\kappa_2$ respectively.

\subsubsection{Holstein-Primakoff transformation}
Since the nanomagnet is primarily aligned along the $x-$axis with small fluctuations in the $yz$-plane, we can utilize the following Holstein-Primakoff transformation,  
\begin{align}
    S_{x,m} &\approx S_m - b^\dagger b,\qquad
    S_{+,m} = S_{y,m} + i S_{z,m} \approx b \:\sqrt{2S_m}, \qquad
    S_{-,m} = S_{y,m} - i S_{z,m} \approx b^\dagger \sqrt{2S_m},
\end{align}
where $S_m$ is the spin magnitude of the nanomagnet and $b, b^\dagger$ represent the magnon annihilation and creation operators, respectively. First, consider the interaction between qubit $j$ and the nanomagnet
\begin{align}
     \mathbf{S}_m \cdot \mathbf{n}_j = (S_m - b^\dagger b) \sin \Theta \cos \Phi + \frac{b + b^\dagger}{2} \sqrt{2S_m} \sin \Theta \sin \Phi + i\frac{b^\dagger - b}{2} \sqrt{2S_m} \cos \Theta.
\end{align}
At the two horizontal contact edges used here, $r=1$ and $\Theta = \pi/2$. For qubit 1, the nanomagnet is coupled at $\phi = 0 \implies \Phi = \varphi_1$, whereas for qubit 2, the relative position of the nanomagnet switches to $\phi = \pi \implies \Phi = \pi + \varphi_2$.
\begin{align}
    &\kappa_1 \mathbf{S}_m \cdot \mathbf{n}_1 = \kappa_1 \qty[(S_m - b^\dagger b) \cos \varphi_1 + \sqrt{\frac{S_m}{2}}(b + b^\dagger) \sin \varphi_1], \nonumber \\    
     &\kappa_2 \mathbf{S}_m \cdot \mathbf{n}_2 = - \kappa_2 \qty[(S_m - b^\dagger b) \cos \varphi_2 +  \sqrt{\frac{S_m}{2}}(b + b^\dagger) \sin \varphi_2].
\end{align}
We can then perform the mapping of the quantized helicity degree of freedom onto the low energy two level system, which gives us
\begin{align}
    \sin  \varphi_i \to  \gamma_z^{(i)} \hat \sigma_z^{(i)}, \quad \cos \varphi_i \to \gamma_0^{(i)} \hat{\mathbb{I}}^{(i)} + \gamma_x^{(i)} \hat \sigma_x^{(i)},
    \label{twolevelprojection}
\end{align}
where as usual $\gamma_0^{(i)}, \gamma_x^{(i)} \ll \gamma_z^{(i)} \approx 1$. Therefore, adding both the qubit-magnon interactions, we get
\begin{align}
     \kappa_1 \mathbf{S}_m \cdot \mathbf{n}_1 +  \kappa_2 \mathbf{S}_m \cdot \mathbf{n}_2 \simeq \sqrt{\frac{S_m}{2}}(b + b^\dagger) (\kappa_1 \sin  \varphi_1 - \kappa_2 \sin  \varphi_2) = \sqrt{\frac{S_m}{2}}(b + b^\dagger) (\kappa_1 \hat\sigma_z^{(1)} - \kappa_2\hat\sigma_z^{(2)}).
\end{align} 
For the easy $x-$axis anisotropic term for the nanomagnet, we can find the corresponding magnonic representation
\begin{align}
    -K S_{x,m}^{\:2} = -K (S_m^2 + (b^\dagger b)^2 - 2S_m b^\dagger b) =  2 K S_m \: b^\dagger b - K \qty[S_m^2 + (b^\dagger b)^2].
\end{align}
The $KS_m^2$ term only offsets the energies, and we neglect the $(b^\dagger b)^2$ term at leading order in $1/S_m$. Hence, we ignore both of them and we see that the anisotropy term gives us the magnon spectrum
\begin{align}
     - K S_{x,m}^{\:2} \simeq \underbrace{2 K S_m}_{\hbar\omega_b} \: b^\dagger b = \hbar \omega_b \: b^\dagger b.
\end{align} 
Putting everything together, the Holstein-Primakoff transformed Hamiltonian (rotated to the diagonal basis) is given by
\begin{align}
    H_\text{HP} = \underbrace{\frac{t_g^{(1)}}{2}\hat\sigma_z^{(1)} + \frac{t_g^{(2)}}{2} \hat\sigma_z^{(2)} +  \hbar \omega_b \: b^\dagger b}_{H_0} + \underbrace{\sqrt{\frac{S_m}{2}} (b + b^\dagger) (\kappa_1 \hat\sigma_x^{(1)} -  \kappa_2 \hat \sigma_x^{(2)})}_{V}.
\end{align}

\subsubsection{Schrieffer-Wolff transformation}
Since the qubits do not interact directly but rather through their mutual coupling to magnons, it is necessary to eliminate the magnonic degrees of freedom and derive a description in which only the qubits remain. A standard tool for performing this reduction is the Schrieffer–Wolff transformation.~\\

The Schrieffer-Wolff transformation uses an anti-Hermitian generator $\mathcal{S}$ such that $e^\mathcal{S} H e^{-\mathcal{S}}$ is block-diagonal upto second order. However, it is alternatively possible to write down a formal compact expression in the operator form purely in terms of $H_0$ and $V$. This is given by 
\begin{align}
    H_\text{eff} = H_0 \underbrace{- \lim_{\eta \to 0^+}\frac{i}{2\hbar} \int_0^\infty \dd t \: e^{- \eta t} \: [V(t), V(0)]}_{H^{(2)}},
\end{align}
where $V(t)$ is the time-evolved operator in the interaction picture, evolving under $H_0$. Let us begin by writing down the form of $V(t)$. Since time evolution of Pauli $\hat\sigma_x^{(j)}$ and $\hat\sigma_y^{(j)}$ is not trivial under a $z-$rotation, we switch to the $\sigma^{\pm}_j$ basis, which is defined as follows
\begin{align}
    \sigma^\pm_j \equiv \hat\sigma_x^{(j)} \pm i \hat\sigma_y^{(j)}.
\end{align}
Under time evolution given by $\hat U_{\sigma_j}(t) = e^{- i H_{\sigma_j} t/ \hbar} = e^{- i \Omega_j \hat\sigma_z^{(j)} t/2}$, the $\sigma^\pm_j$ evolve in a very simple way
\begin{align}
    \sigma^\pm_j (t) \equiv \overline\sigma^\pm_j= \hat\sigma^\pm_j \: e^{\pm i \Omega_j t}.
\end{align} 
Similarly, since the magnons follow the standard bosonic commutator algebra, they evolve under $U_b(t) = e^{-i H_b t/\hbar} = e^{- i \omega_b b^\dagger b \: t}$ in a similar fashion
\begin{align}
    b(t) \equiv \overline b&= b \: e^{- i \omega_b t}, \qquad
    b^\dagger(t)\equiv \overline b ^\dagger = b^\dagger \:  e ^{+i \omega_b t}.
\end{align}
We can now proceed towards arranging the commutator $[V(t), V(0)]$
\begin{align}
    =\frac{S_m}{2} \qty[\kappa_1 \frac{(\overline \sigma^+_1 + \overline \sigma^-_1)}{2} (\overline b + \overline b^\dagger) -\kappa_2 \frac{(\overline \sigma^+_2 + \overline \sigma^-_2)}{2} (\overline b + \overline b^\dagger), \kappa_1 \frac{( \sigma^+_1 +  \sigma^-_1)}{2} (b + b^\dagger) - \kappa_2 \frac{( \sigma^+_2 +\sigma^-_2)}{2} (b + b^\dagger) ].
\end{align}  
At this point, it is worth noting that terms like $[(\overline \sigma^+_j + \overline \sigma^-_j)(\overline b + \overline b^\dagger), ( \sigma^+_j +  \sigma^-_j)(b + b^\dagger)]$ for $j = 1,2$  will just renormalize the energies of the single-qubit terms, and do not contribute to the two-qubit interaction. We can safely omit these terms for estimating the two-qubit interaction.
\begin{align}
    \frac{[V(t), V(0)]}{\kappa_1 \kappa_2 S_m / 8} = - \big((\overline \sigma^+_1 + \overline \sigma^-_1)( \sigma^+_2 +\sigma^-_2) &+ ( \sigma^+_1 + \sigma^-_1)( \overline \sigma^+_2 +\overline \sigma^-_2)\big) [\overline b + \overline b^\dagger, b + b^\dagger]  \nonumber \\
    =  (e^{i \omega_b t} - e^{-i \omega_b t}) \big(\sigma_1^+ \sigma_2^+ & (e^{i \Omega_1 t} + e^{i \Omega_2 t}) + \sigma_1^+ \sigma_2^- (e^{i \Omega_1 t} + e^{-i \Omega_2 t}) \nonumber\\ 
    &+ \sigma_1^- \sigma_2^+ (e^{-i \Omega_1 t} + e^{i \Omega_2 t}) + \sigma_1^- \sigma_2^- (e^{-i \Omega_1 t} + e^{-i \Omega_2 t}) \big).
\end{align}
Now all that remains is to evaluate the integral $ - i/(2\hbar) \: \lim_{\eta \to 0^+} \int_{0}^{\infty} \dd t \, e^{-\eta t} \, [V(t), V(0)]$. We see that all the coupling amplitudes are a sum of $e^{i \Delta t}$'s. Therefore, we can simply calculate the integral $ - i/(2\hbar) \: \lim_{\eta \to 0^+}\int_{0}^{\infty} \dd t \: e^{(i\Delta - \eta )t}$ and evaluate it for every exponential term we see.
\begin{align}
    - \frac{i}{2 \hbar}\lim_{\eta \to 0^+} \int_{0}^\infty \dd t \: e^{(i\Delta - \eta )t} = - \frac{i}{2 \hbar} \lim_{\eta \to 0^+} \qty(\frac{e^{(i\Delta - \eta)t}}{i\Delta - \eta}) \Bigg|_0^\infty = -\frac{i}{2 \hbar} \qty( -\frac{1}{i \Delta} ) = \frac{1}{2 \Delta \hbar}.
\end{align}
Conveniently, all the combinations $\sigma_1^p \sigma_2^{p'}$ (with $p, p' \in \{\pm\}$) have the same prefactors and they simply add up.
\begin{align}
    \!\!\!\!\frac{\hat H^{(2)}}{\kappa_1 \kappa_2 S_m/{16 \hbar}} &= \qty(\frac{1}{\Omega_1 + \omega_b}  - \frac{1}{\Omega_1 - \omega_b} + \frac{1}{\Omega_2 + \omega_b} - \frac{1}{\Omega_2 - \omega_b}) (\sigma_1^+ \sigma_2^+  + \sigma_1^- \sigma_2^+ + \sigma_1^+ \sigma_2^- + \sigma_1^- \sigma_2^-) \nonumber \\
    & = - 2 \omega_b \qty(\frac{1}{\Omega_1^2 - \omega_b^2} + \frac{1}{\Omega_2^2 - \omega_b^2}) (4 \hat \sigma_x^{(1)} \: \hat\sigma_x^{(2)}),
\end{align}
which finally gives us the qubit-qubit interaction mediated via magnonic excitations,
\begin{align}
    \hat H^{(2)} = {-\frac{\kappa_1 \kappa_2  S_m \omega_b}{2 \hbar}} \qty(\frac{1}{\Omega_1^2 - \omega_b^2} + \frac{1}{\Omega_2^2 - \omega_b^2}) \hat{\sigma}_x^{(1)} \otimes \hat{\sigma}_x^{(2)} = - \hbar g \: \hat{\sigma}_x^{(1)} \otimes \hat{\sigma}_x^{(2)},
\end{align}
where $g = \kappa_1 \kappa_2 S_m \omega_b/2\hbar^2 [(\Omega_1^2- \omega_b^2)^{-1} + (\Omega_2^2- \omega_b^2)^{-1}]$ is the coupling coefficient. The calculation assumes $\kappa_i \sqrt{S_m/2} \ll \hbar |\Omega - \omega_b|$, so that the magnon mode remains off resonance. This is similar in form to the two-qubit interaction obtained via exchange coupling, with an additional advantage of a convenient scaling mechanism that can be utilized to create a network of qubits 
\begin{align}
    \hat H^{(2)}_\text{network} = \sum_{\langle i, \: j \rangle} -\hbar g_{ij} \: \hat \sigma_x^{(i)} \otimes \hat \sigma_x^{(j)}, \qquad \text{with} \:\: g_{ij} = \frac{\kappa_i \kappa_j S_m \omega_b}{2\hbar^2} \qty(\frac{1}{\Omega_i^2 - \omega_b^2} + \frac{1}{\Omega_j^2 - \omega_b^2}) ,
\end{align}
where the sum over $\langle i, \: j \rangle$ is a sum over the nearest-neighbor qubits on the lattice network.
\end{document}